\documentclass[aps,prc,showpacs,onecolumn,preprintnumbers,superscriptaddress,nofootinbib,floatfix,10pt]{revtex4-1}
\usepackage{graphicx}
\usepackage{amsmath,amssymb}
\usepackage[colorlinks=true,linkcolor=blue,citecolor=blue,urlcolor=blue]{hyperref}
\usepackage{physics}
\usepackage{url}

\begin{document}
\title{The Deuteron Missing-Mass Spectrum in the 
$K^{-} + {}^{3}\mathrm{He} \to \pi\Sigma d$ Reaction: 
Interplay of $\Lambda(1405)$ and $\bar{K}NN$ Dynamics}

\author{Sajjad Marri}
\email{marri@iut.ac.ir}
\affiliation{Department of Physics, Isfahan University 
of Technology, Isfahan 84156-83111, Iran}
\author{Ahmad Naderi Beni}
\email{anaderi@tvu.ac.ir}
\affiliation{Department of Basic Sciences, Technical and 
Vocational University (TVU), Tehran, Iran}
\date{\today}

\begin{abstract}
We investigate the reaction $K^- + {}^{3}\mathrm{He}\to\pi^{0}\Sigma^{0}d$ 
within a dynamical four-body Faddeev AGS framework. The calculation 
incorporates multiple-scattering and coupled-channel effects, providing a 
consistent treatment of the $\bar{K}N$ interaction embedded in the four-body 
system. The $\pi^{0}\Sigma^{0}$ invariant-mass spectrum, corresponding to 
the deuteron missing-mass distribution, is analyzed in detail for several 
incident kaon momenta. The results indicate that the spectrum is largely 
governed by the subthreshold $\bar{K}N(I=0)$ dynamics associated with the 
$\Lambda(1405)$ resonance, while the detailed spectral shape depends 
sensitively on the underlying $\bar{K}N$ interaction model and the coupling 
to additional few-body configurations. Our findings suggest that possible 
$\bar{K}NN$-related effects do not appear as a distinct separate peak, but 
rather manifest themselves through modifications of the $\Lambda(1405)$-dominated 
spectrum. These results highlight the importance of a consistent few-body 
treatment for the interpretation of kaon-induced experimental spectra.
\end{abstract}
\maketitle
\section{Introduction}
\label{intro}
The low-energy $\bar{K}N$ interaction is strongly attractive and plays a key role 
in the formation of exotic hadronic systems~\cite{kn1,kn2,kn3,kn33,kn6,kn7,ouu1,ouu2}. 
In particular, the $\Lambda(1405)$ resonance is widely interpreted as a quasi-bound 
$\bar{K}N$ state embedded in the $\pi\Sigma$ continuum, with a structure governed 
by coupled-channel dynamics~\cite{kn8,kn9}. This resonance is therefore expected to 
act as a doorway for the formation of kaonic nuclear states such as the simplest 
$\bar{K}NN$ system, $K^-pp$~\cite{ph1,ph2,ph3,ph4,ph5,ch1,ch2,ch3,ch4,ch5,ch6,ch7,ch8}.

Experimentally, several attempts have been made to identify a $K^-pp$ quasi 
bound state in different reactions. Early evidence was reported by the FINUDA 
collaboration in stopped $K^-$ absorption on light nuclei, where a peak in the 
$\Lambda p$ invariant-mass spectrum was interpreted as a deeply bound state 
\cite{agn}. A similar claim was later made by the DISTO collaboration in the 
$pp \to K^+ \Lambda p$ reaction at 2.85 GeV~\cite{yam}. However, subsequent 
measurements by the HADES collaboration in $pp$ collisions at 3.5 GeV did not 
confirm a clear signal~\cite{had}. 

More recent and systematic studies have been carried out at J-PARC. The E15 
collaboration investigated the $^{3}\mathrm{He}(K^-,n)\Lambda p$ reaction using 
in-flight kaons and reported a structure below the $\bar{K}NN$ threshold in the 
$\Lambda p$ invariant-mass spectrum~\cite{e151,e152,e153}. Updated analyses with 
higher statistics and improved reconstruction techniques have been reported in 
subsequent publications, providing further constraints on the possible $K^-pp$ 
signal \cite{e153}. Despite these efforts, the interpretation of the observed 
structure remains under active discussion.

The $\Lambda(1405)$ resonance itself has been extensively studied in various 
reactions. High-statistics photoproduction measurements by the CLAS collaboration 
in the $\gamma p \to K^+ (\pi\Sigma)^{0}$ reaction revealed a strong channel 
dependence of the $\pi\Sigma$ invariant-mass distributions, supporting the 
two-pole structure predicted by chiral unitary approaches~\cite{clas1,clas2,clas3}. 
Complementary information has been obtained from kaon-induced reactions, such 
as the $K^- d\to(\pi\Sigma)^{0}n$ process studied in the J-PARC E31 experiment, 
which provides direct access to the $\bar{K}N$ interaction below threshold and 
the line shape of the $\Lambda(1405)$ in different charge channels~\cite{e31}. 
Additional constraints on the $\bar{K}N$ interaction near threshold have been 
obtained from kaonic hydrogen measurements by the SIDDHARTA collaboration~\cite{baz}.

On the theoretical side, the $\Lambda(1405)$ is successfully described 
within chiral unitary approaches as a dynamically generated state arising 
from coupled-channel $\bar{K}N$--$\pi\Sigma$ interactions~\cite{kn3,Hyodo2012}. 
Based on this framework, numerous studies have investigated the $K^{-}pp$ 
and $K^- d$ systems using variational calculations, Faddeev equations, and 
coupled-channel approaches, predicting a quasi-bound $\bar{K}NN$ state with 
model-dependent binding energies and widths \cite{ph1,ph3,ch8,kl1,kl2,kl3,kl4,kl5,kl6}.

More recently, attention has been focused on the observability of these states 
in realistic reactions. Detailed theoretical studies of kaon-induced reactions 
on light nuclei, such as $K^{-}+{}^{3}\mathrm{He}\to(\pi\Sigma N)+N$, have 
demonstrated that the invariant-mass spectra are strongly affected by multiple 
scattering, channel coupling, and final-state interactions 
\cite{sec1,spd1,spd2}. These analyses suggest that signals associated with 
$\bar{K}NN$ dynamics may not necessarily appear as distinct peaks, but rather 
as modifications of the dominant $\Lambda(1405)$ structure. Compared with the 
deuteron target, the $^{3}\mathrm{He}$ nucleus provides access to a genuine 
four-body system and allows the investigation of the interplay between the 
$\bar{K}N$ interaction and the dynamics of two correlated nucleons, making it 
a particularly suitable environment for studying possible $\bar{K}NN$-related 
effects.

Overall, both experimental and theoretical investigations indicate that the 
identification of a $K^-pp$ bound state, as well as its separation from the 
underlying $\Lambda(1405)$ dynamics, is highly nontrivial and strongly 
dependent on the reaction mechanism and the treatment of the $\bar{K}N$ 
interaction. A consistent few-body framework incorporating coupled-channel 
dynamics is therefore essential for a reliable interpretation of invariant-mass 
spectra in antikaon-induced reactions on light nuclei.

\begin{figure}[h]
\centering
\includegraphics[width=8.5cm]{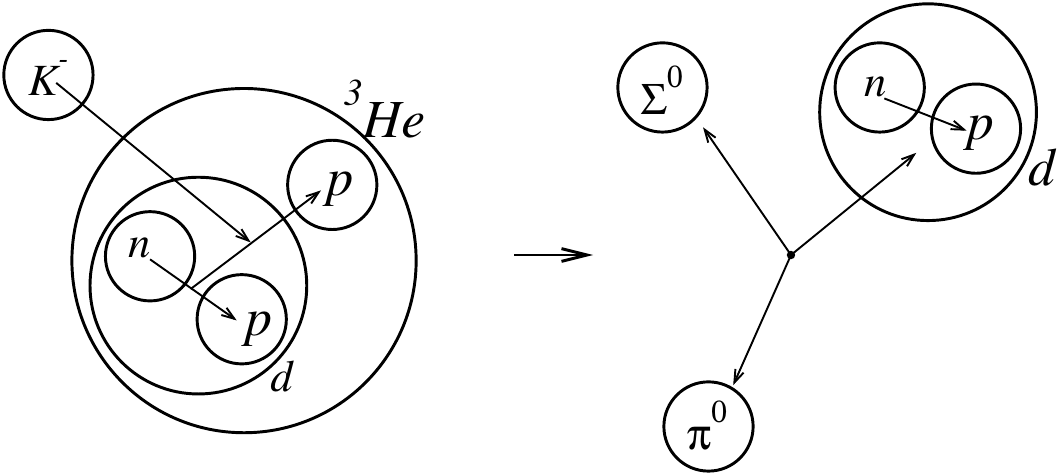} 
\caption{(Color online) Schematic representation of the transition 
$K^{-} + {}^{3}\mathrm{He} \to \pi^{0}\Sigma^{0} + d$. 
The $^{3}\mathrm{He}$ nucleus is modeled as a $d$--$p$ cluster.}
\label{fig1}
\end{figure}

In our previous study, we investigated the $K^{-} + {}^{3}\mathrm{He}\to\pi^{0}\Sigma^{0}d$ 
reaction in order to explore the possible manifestation of the $\Lambda(1405)$ 
resonance in the deuteron missing-mass and $\pi\Sigma$ invariant-mass spectrum 
\cite{our1}. By modeling the $^{3}\mathrm{He}$ nucleus as a $d$--$p$ cluster, the 
reaction mechanism was reduced to an effective three-body $\bar{K}Nd$ system with 
quantum numbers $J = 1/2$ and $I = 0$, as illustrated in Fig.~\ref{fig1}. This 
simplification enabled a systematic investigation of multiple-scattering effects 
as well as the role of coupled channels. The results indicated that the $\Lambda(1405)$ 
provides the dominant contribution to the mass spectrum and exhibits strong sensitivity 
to the underlying $\bar{K}N$ interaction.

Further insight into these dynamics was obtained in Ref.~\cite{our2}, where the 
reaction $K^- + {}^{3}\mathrm{He} \to (\pi\Sigma p) + n$ was studied within a 
four-body Faddeev-AGS framework~\cite{n6}. In that work, particular attention was 
paid to the neutron missing-mass and $\pi\Sigma p$ invariant-mass spectrum. The 
analysis showed that these observables are largely governed by subthreshold 
$\bar{K}NN$ dynamics, while the visibility of a $K^- pp$ quasi-bound-state signal 
depends sensitively on the choice of the $\bar{K}N$ interaction model.

Building upon these studies~\cite{our1,our2}, the present work performs a 
dynamical four-body AGS calculation for the $K^- + {}^{3}\mathrm{He}\to\pi^{0}\Sigma^{0}d$ 
reaction. In contrast to the earlier three-body approximation~\cite{our1}, the 
reaction mechanism and final-state interactions are treated here within a unified 
four-body framework, explicitly incorporating four-body multiple scattering, while 
the coupling to the $\pi\Sigma$ channel is treated through the exact optical 
$\bar K N-\pi\Sigma$ interaction. This approach ensures a consistent implementation 
of four-body unitarity and thereby provides a more consistent few-body description 
of the reaction dynamics. As a result, it allows for a more reliable assessment of 
the origin of structures observed in the $\pi\Sigma$ invariant-mass spectrum, in 
particular regarding the interplay between the $\Lambda(1405)$ resonance and possible 
$\bar{K}NN$ quasi-bound states.

The primary objective of this study is to clarify the origin of structures 
observed in the $\pi\Sigma$ invariant-mass spectrum, which is directly related 
to the deuteron missing-mass distribution. In particular, we aim to determine 
whether a distinct signature associated with the $\Lambda(1405)$ resonance or 
a related $\bar{K}NN$ quasi-bound state emerges as a separate peak, or whether 
the $\bar{K}NN$ dynamics manifests only through modifications of the dominant 
$\Lambda(1405)$ signal. A detailed analysis of the sensitivity of the spectrum 
to the underlying $\bar{K}N$ interaction is therefore essential for a consistent 
interpretation of current and forthcoming experimental data on antikaon-induced 
reactions on light nuclei.

The paper is organized as follows. In Section~\ref{formula}, we outline the 
formalism used to calculate the transition amplitude for the 
$K^- +{}^{3}\mathrm{He}\to\pi^{0}\Sigma^{0}d$ reaction. Section~\ref{put} 
introduces the input interactions, while Section~\ref{result} presents and 
discusses the resulting deuteron momentum spectrum, or equivalently the 
$\pi\Sigma$ invariant-mass spectrum. Finally, Section~\ref{conc} summarizes 
the main conclusions of this work.
\section{Faddeev treatment of \(K^-+{}^3\mathrm{He} \to \pi^{0}\Sigma^{0} +d\) reaction}
\label{formula}

In this work, the $K^- + {}^{3}\mathrm{He} \to\pi^{0}\Sigma^{0}d$ reaction 
is investigated within the Faddeev AGS framework, which provides a rigorous 
treatment of few-body scattering processes with coupled-channel dynamics. 
The $K^- \, ^3\mathrm{He}$ system constitutes a genuine four-body problem 
involving one antikaon and three nucleons, where multiple scattering and 
rearrangement processes play a crucial role.

A central ingredient of the AGS formalism is the decomposition of the 
four-body system into interacting subsystems, leading to a set of coupled 
integral equations for transition operators. For the present system, this 
procedure results in a finite number of distinct interaction channels, 
which are determined by the possible partitions of the particles and the 
allowed quantum numbers.

The number of independent channels is constrained by the total spin and 
isospin of the system, as well as by the symmetry requirements associated 
with the three identical nucleons. In particular, the total wave function 
of the nucleon subsystem must be antisymmetric under particle exchange, 
which imposes strict correlations between spin and isospin configurations. 
For instance, a symmetric spin state of the nucleon pair ($S_{NN}=1$) must 
be accompanied by an antisymmetric isospin state ($I_{NN}=0$), and vice 
versa. These symmetry constraints significantly reduce the number of 
admissible configurations and play a key role in determining the structure 
of the coupled-channel equations.

The requirement of specific total quantum numbers, such as $I_{\text{total}}=0$ 
and $S_{\text{total}}=1/2$ for the $K^- \, ^3\mathrm{He}$ system, further 
constrains the allowed spin and isospin configurations of the subsystems. 
In particular, the total spin $S_{\text{total}}=1/2$ of the three-nucleon 
system arises from combinations of nucleon-pair states that are consistent 
with the overall antisymmetry of the wave function.

Taking into account both the total quantum numbers and the symmetry constraints 
imposed by the identical nucleons, the number of independent interaction channels 
is significantly reduced. While the full set of partitions leads to a larger 
number of possible configurations, only a subset of them satisfies all symmetry 
and conservation requirements. For the present system, this results in 12 
independent channels within the AGS framework.

The transition amplitudes between the different partitions of the $\bar{K}NNN$ 
system are described by a set of coupled integral equations, which form the basis 
of the AGS formalism~\cite{our3,sh1}.
\begin{equation}
\begin{split}
& \mathcal{A}^{I_{i}I_{j},\mu\nu}_{\sigma(i)\rho(j)}=
\mathcal{R}^{I_{i}I_{j},\mu\nu}_{\sigma(i)\rho(j)}+
\sum_{\omega;kl;\lambda\kappa}\sum_{I_{k},I_{l}}
\mathcal{R}^{I_{i}I_{k},\mu\lambda}_{\sigma(i)\omega(k)} \\
& \,\hspace{4.6cm}\times\theta^{\omega;I_{k}I_{l}}_{kl;\lambda\kappa} \, 
\mathcal{A}^{I_{l}I_{j},\kappa\nu}_{\omega(l)\rho(j)},
\end{split}
\label{uq1}
\end{equation}
where $\mathcal{A}^{I_{i}I_{j},\mu\nu}_{\sigma(i)\rho(j)}$ is the Faddeev 
transition amplitude from $\rho$ to $\sigma$ partition. 

\begin{equation} 
\begin{split}
\qquad \rho,\sigma \,\mathrm{and} \, 
& \omega \in \{  \\ 
& (1): \bar{K}+N(NN)_{I_{NN}=0,1}, \\
& (2): N+\bar{K}(NN)_{I_{NN}=0,1}, \\
& \hspace{0.75cm} N+[N(\bar{K}N)_{I_{\bar{K}N}=0,1}]^{s=0,1}, \\
& (3): (NN)_{I_{NN}=0,1}+(\bar{K}N), \\
& \hspace{0.75cm} (\bar{K}N)_{I_{\bar{K}N}=0,1}+(NN)\\
& \}.
\end{split}
\label{uq2}
\end{equation}

In order to specify the spectator and interacting particles in 
the two- and three-body subsystems, we introduce the particle 
indices $i$, $j$, and $k$. The isospin of interacting particles 
$jk$ is denoted by $I_i$, while the indices $\mu$ and $\nu$ 
label the separable expansion terms of the subamplitudes (see 
Eq.~\ref{uq2}).

The operators $\mathcal{R}^{I_{i}I_{j},\mu\nu}_{\sigma(i)\rho(j)}$ 
represent the driving terms of the AGS equations, describing the 
effective interaction mediated by particle or quasi-particle exchange 
between the channels $\sigma$ and $\rho$. The quantities 
$\theta^{\sigma;I_{i}I_{j}}_{ij;\mu\nu}(\epsilon_{\sigma})$ denote the 
corresponding coupling matrix elements, which encode the transition 
dynamics between different partitions.

Both $\mathcal{R}$ and $\theta$ serve as essential inputs to the 
four-body AGS equations and are constructed from solutions of the 
underlying two- and three-body subsystems. 

To this end, we briefly recall the three-body AGS equations. 
For a system consisting of three particles $i$, $j$, and $k$, 
the corresponding equations can be written as~\cite{n6,ph4,ch1}:
\begin{equation}
\begin{split}
& \mathcal{K}_{ij}^{\sigma;I_{i} I_{j}}=
(1-\delta_{ij})\mathcal{M}_{ij}^{\sigma;I_{i} I_{j}} \\
& \hspace{1.1cm} +\sum_{k\neq i,I_{k}}\mathcal{M}_{ik}^{\sigma;I_i I_k} \,
\tau_{k,I_k}^{\sigma} \, \mathcal{K}_{kj}^{\sigma;I_k I_j}, \hspace{0.5cm}\sigma=1,2
\end{split}
\label{uq3}
\end{equation}
where $\mathcal{K}_{ij}^{\sigma;I_i I_j}$ denotes the transition amplitude 
between the partitions $i$ and $j$. For the $\bar{K}NN$ subsystem, the 
Faddeev partitions are given by
\begin{equation} 
\begin{split}
i,j,k \in \big\{ \;
& \bar{K} + (NN)_{I_{NN}=0,1}, \\
& N + (\bar{K}N)_{I_{\bar{K}N}=0,1}
\;\big\},
\end{split}
\label{uq3a}
\end{equation}
where the isospin of the nucleon pair determines the physical configuration: 
$I_{NN}=0$ corresponds to the $K^- d$ channel, while $I_{NN}=1$ is associated 
with the $K^-pp$ configuration. For the $NNN$ subsystem, one has
\begin{equation} 
i,j,k \in \big\{ \;
N + (NN)_{I_{NN}=0,1}
\;\big\}.
\label{uq3b}
\end{equation}

The operator $\mathcal{M}_{ij}^{\sigma;I_i I_j}$ represents the corresponding 
driving terms, and $\tau_{k,I_k}^{\sigma}$ stands for the two-body $t$-matrices 
embedded in the three-body system. In the present formulation, the total isospin 
of the interacting particles constrains the allowed spin configurations of the 
system. As a result, the baryonic spin degrees of freedom are not treated 
explicitly, and all operators are labeled solely by isospin indices.

For an efficient solution of the three-body equations, it is convenient 
to express both the transition amplitudes and the driving terms in a 
separable form. This representation reduces the integral equations in 
Eq.~(\ref{uq3}) to a system that is more amenable to numerical treatment. 

In the present work, we employ the energy-dependent pole expansion (EDPE) 
method, following the formulation described in Ref. \cite{n7}. This separable 
representation plays a central role in reducing the computational complexity 
of the AGS equations. Within this approach, the Faddeev transition amplitudes 
are represented in a separable form as follows:
\begin{equation}
\mathcal{K}_{ij}^{\sigma;I_i I_j}(q,q';\epsilon)=
\sum_{\mu{,}\nu}^{N_{r}} 
u^{\sigma}_{\mu,iI_{i}}(q,\epsilon) 
\theta^{\sigma;I_{i}I_{j}}_{ij;\mu\nu}(\epsilon) 
u^{\sigma}_{\nu,jI_{j}}(q',\epsilon),
\label{uq4}
\end{equation} 
where $u^{\sigma}_{\mu,i I_i}$ denotes the form factors associated with the 
interacting subsystems, and $\theta^{\sigma; I_i I_j}_{ij;\mu\nu}(\epsilon)$ 
represents the corresponding coupling matrix elements describing transitions 
between different three-body partitions. The variables $q$ and $q'$ denote 
the momenta of the spectator particle in channels $i$ and $j$, respectively.

The eigenfunctions $u^{\sigma}_{\mu,i I_i}(q,\epsilon)$ appearing in 
Eq.~(\ref{uq4}) are obtained by solving the corresponding homogeneous 
Faddeev equations, which determine the pole structure of the three-body 
subsystem. These eigenfunctions form the basis of the separable expansion 
used in the EDPE method.
\begin{equation}
\begin{split}
& u^{\sigma}_{\mu,iI_{i}}(q,\epsilon)=
\frac{1}{\lambda_{\mu}}
\sum\limits_{j\neq{i},I_{j}}\int 
\mathcal{M}_{ij}^{\sigma;I_{i}I_{j}}(q,q';\epsilon)\, 
\tau^{\sigma}_{jI_{j}} 
\big(\epsilon \big) \\
& \hspace{1.6cm}\times 
u^{\sigma}_{\mu,jI_{j}}(q',\epsilon)d^{3}q^{\prime},
\end{split}
\label{uq5}
\end{equation}

By solving Eq.~(\ref{uq5}), one can determine the binding energy $B$ 
of the three-body $\bar{K}NN$ system, together with the corresponding 
form factors $u^{\alpha}_{\mu,i I_i}(q,B)$ and eigenvalues $\lambda_{\mu}$ 
evaluated at $\epsilon = B$.

The form factors are normalized according to the condition
\begin{equation}
\sum_{i} \int u^{\sigma}_{\mu,iI_{i}}(q,B) 
\tau^{\sigma}_{iI_{i}} \big(q,B\big) 
u^{\sigma}_{\nu,iI_{i}}(q,B)d^{3}q =-\delta_{\mu\nu}.
\label{uq6}
\end{equation}

In Eq.~(\ref{uq5}), the form factors are defined at a fixed energy 
$\epsilon_{\sigma} = B_{\sigma}$, corresponding to the binding energy 
of the three-body subsystem. To extend these form factors beyond this 
on-shell point and allow for a consistent description over a broader 
energy and momentum range, an extrapolation procedure is employed.

In the present work, this extension is carried out by 
\begin{equation}
\begin{split}
& u^{\sigma}_{\mu,iI_{i}}(q,\epsilon)=
\frac{1}{\lambda_{\mu}}
\sum\limits_{j\neq{i},I_{j}}\int
\mathcal{M}_{ij}^{\sigma;I_{i}I_{j}}(q,q';\epsilon)\, \\
& \hspace{3cm}\times \tau^{\sigma}_{jI_{j}} 
\big(q',B\big) 
u^{\sigma}_{\mu,jI_{j}}(q',B)
d^{3}q^{\prime}.
\end{split}
\label{uq7}
\end{equation}

After determining the eigenfunctions $u^{\sigma}_{\mu,i I_{i}}(q,\epsilon_{\sigma})$, 
the effective EDPE propagators $\theta(\epsilon_{\sigma})$ introduced in 
Eq.~(\ref{uq4}) can be constructed as follows, which encode the energy 
dependence of the separable representation.
\begin{equation}
\begin{split}
& \big((\theta(\epsilon))^{-1}\big)_{\mu\nu}
=\sum_{iI_{i}}\int
\big[u^{\sigma}_{\mu,iI_{i}}(q,B)
\tau^{\sigma}_{iI_{i}} \big(q,B\big) \\
& \hspace{2.cm} -u^{\sigma}_{\mu,iI_{i}}(q,\epsilon)
\tau^{\sigma}_{iI_{i}}\big({q,\epsilon}\big)
\big] u^{\sigma}_{\nu,iI_{i}}(q,\epsilon)d^{3}q.
\end{split}
\label{uq8}
\end{equation}

In addition to the [3+1] partitions, configurations with two interacting 
pairs ([2+2]) must also be included for a complete description of the 
four-body dynamics. The formalism requires as input the form factors 
corresponding to configurations with two independent interacting pairs, 
namely the $(\bar{K}N)(NN)$ subsystem. For these configurations, the 
vertex functions and the corresponding EDPE propagators must be defined 
for each state. The associated equations read
\begin{equation}
\begin{split}
& \mathcal{Y}^{\sigma}_{ij;I_{i}I_{j}}=\mathcal{W}^{\sigma}_{ij;I_{i}I_{j}}+
\mathcal{W}^{\sigma}_{ij;I_{i}I_{j}}
\tau^{\sigma}_{jI_{j}}\mathcal{Y}^{\sigma}_{jj;I_{j}I_{j}}, \\
& \mathcal{Y}^{\sigma}_{jj;I_{j}I_{j}}=\mathcal{W}^{\sigma}_{ji;I_{j}I_{i}}
\tau^{\sigma}_{iI_{i}}\mathcal{Y}^{\sigma}_{ij;I_{i}I_{j}}, \,\,\,\,\, \sigma=3
\end{split}
\label{uq9}
\end{equation}
where the operators $\mathcal{Y}^{\sigma}_{ij;I_{i}I_{j}}$ denote the 
Faddeev transition amplitudes between the partitions
\begin{equation} 
\begin{split}
i,j \in \big\{ \;
& (1): \bar{K}N + (NN)_{I_{NN}=0,1}, \\
& (2): NN + (\bar{K}N)_{I_{\bar{K}N}=0,1}
\;\big\}.
\end{split}
\label{uq9a}
\end{equation}

\begin{figure} 
\centering
\includegraphics[width=8.5cm]{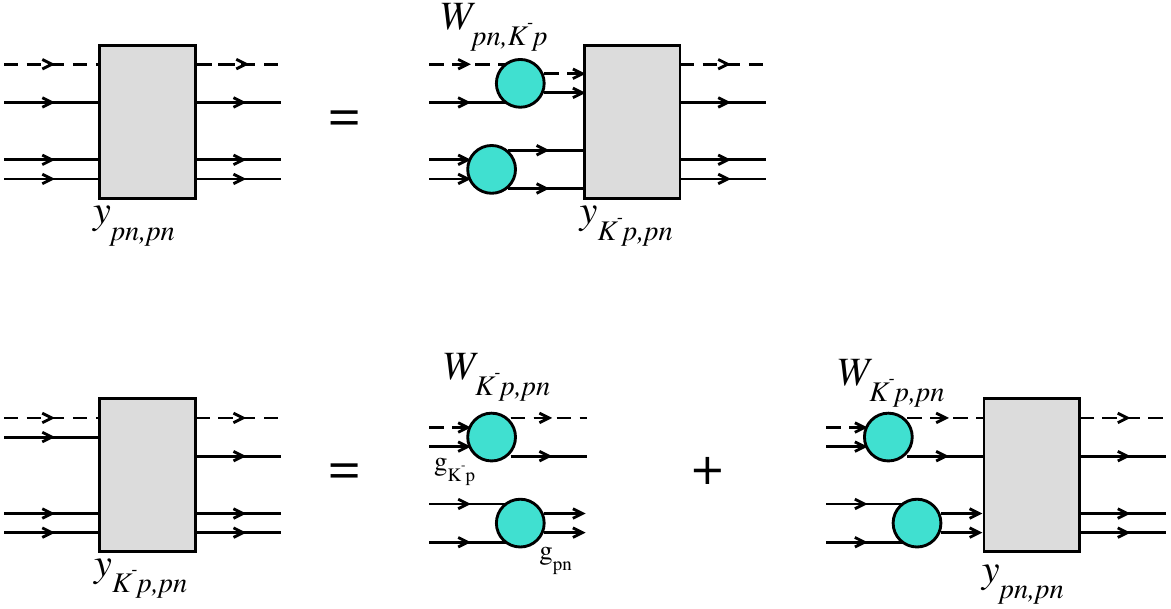} 
\caption{(Color online) Diagrammatic representation of the equations (\ref{uq9}) 
for the transition amplitudes $\mathcal{Y}^{\sigma}_{ij;I_{i}I_{j}}$ of the 
$(\bar{K}N)-(NN)$ system. The symbols $g_{\bar{K}N}$ and $g_{KN}$ are the form 
factors of the $\bar{K}N$ and $NN$ interactions, respectively.}
\label{fig2}
\end{figure}

The operator $\mathcal{W}^{\sigma}_{ij;I_{i}I_{j}}$ represents the corresponding 
effective interaction kernels. The graphical representation of Eq.~(\ref{uq9}) 
for the channels $\sigma=3$ is shown in Fig.~\ref{fig2}.

In analogy to the treatment of the [3+1] partitions, the eigenfunctions 
$u^{\sigma}_{\mu;i I_{i}}$ are obtained by solving the corresponding 
homogeneous Faddeev equations,

\begin{equation}
\begin{split}
& u_{\mu,iI_{i}}^{\sigma}(q,\epsilon_{\sigma})=\frac{1}{\lambda^{\sigma}_{\mu}} 
\int d^{3}q' \, \mathcal{W}^{\sigma}_{ij;I_{i}I_{j}}(q,q';\epsilon_{\sigma}) \\
& \hspace{2cm} \times \tau^{\sigma}_{jI_{j}}(\epsilon_{\sigma})\, 
u_{\mu,jI_{j}}^{\sigma}(q',\epsilon_{\sigma}).
\end{split}
\label{uq10}
\end{equation}

\begin{figure}[h]
\centering
\includegraphics[width=8.5cm]{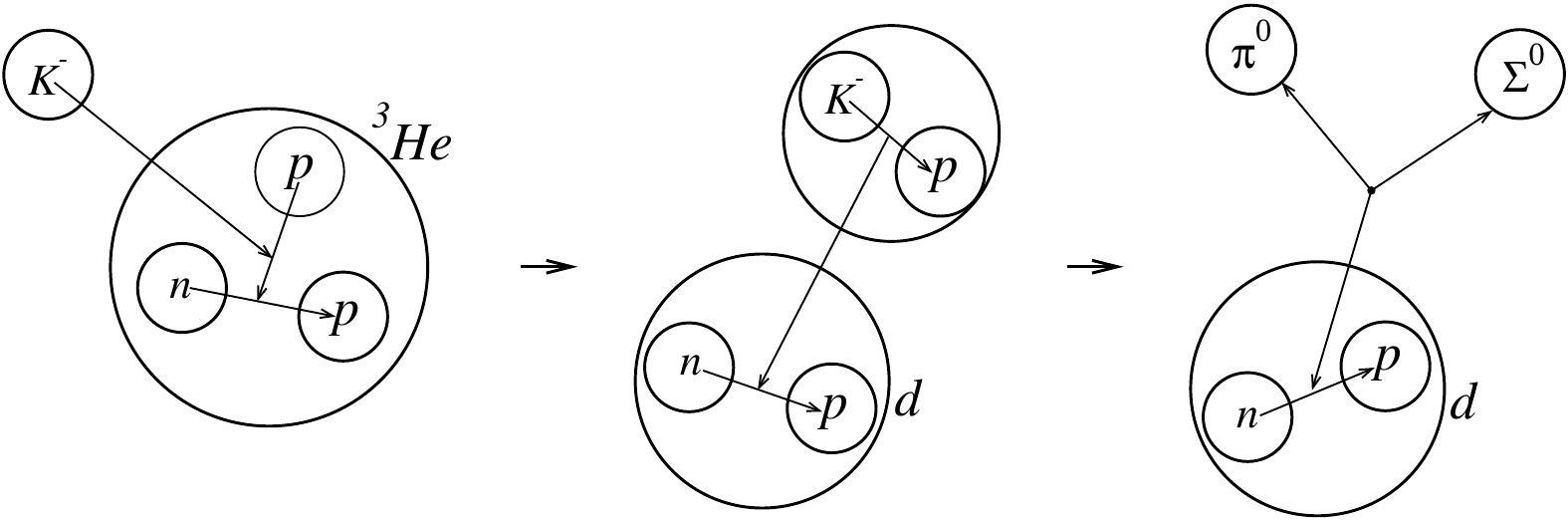} 
\caption{(Color online) Schematic representation of the transition from 
\( K^{-} + \mathrm{^{3}He} \) to \( d + (\pi\Sigma ) \) final state.}
\label{fig3}
\end{figure}

The transition from the initial \(K^- + {}^{3}\mathrm{He}\) state to the 
final \(d + \pi\Sigma\) channel proceeds through a sequence of nontrivial 
reaction mechanisms. In a representative process, the system first evolves 
into an intermediate configuration consisting of a deuteron and a 
\((\bar{K}N)_{I=0}\) subsystem, as illustrated in Fig.~\ref{fig3}. 
Subsequently, the $\bar{K}N$ pair converts into the $\pi\Sigma$ channel, 
leading to the observed final state.

In principle, a direct transition to the \(d + \pi\Sigma\) channel may 
also occur. However, within the present calculation, the four-body AGS 
equations are solved in a one-channel framework, in which the 
$\bar{K}N(-\pi\Sigma)$ interaction is incorporated via an effective 
optical potential~\cite{t12}. As a consequence, explicit $\pi\Sigma $ 
intermediate channels are not treated dynamically, and the direct 
production mechanism is not included explicitly.

At this stage, the dynamics corresponds to a genuine four-body system 
involving an antikaon interacting with a three-nucleon cluster. The 
scattering amplitude ($T$) for the reaction 
$K^{-} + {}^{3}\mathrm{He} \to d + (\pi\Sigma)$ can then be defined 
as~\cite{our2,our4}
\begin{equation}
\begin{split}
& \mathcal{T} = 
 \sum_{I=0,1} \sum_{\mu\lambda\nu} \mathcal{A}^{I0,\mu\lambda}_{1(1)3(2)} 
 (P_{K^{-}},p;E) \\ 
&\hspace{0.3cm} \times ~\theta^{\sigma=3}_{\lambda\nu} (p,E) ~u^{3}_{\nu,2I=0}(q,E)
 ~\tau_{\pi\Sigma-\bar{K}N}^{(I=0)}(p,q;E)
~g_{\pi\Sigma}^{(I=0)}(k). 
\end{split}
\label{uq12}
\end{equation}

Here, \( g_{\pi\Sigma}^{(I=0)} \) denotes the two-body \(\pi\Sigma\) form 
factor in the isospin-zero channel, while \( u^{3}_{\nu,2I=0} \) represents 
the corresponding eigenvector obtained from Eq.~(\ref{uq10}). The Jacobi 
momenta are defined as follows: $k$ is the relative momentum of the $\pi\Sigma$ 
pair, $q$ denotes the relative momentum within the nucleon pair ($pn$), and 
$p$ is the relative momentum between these two subsystems in the overall 
center-of-mass frame.

Based on Eq.~(\ref{uq8}), the Faddeev indices ($i$, $j$, and $k$), as well as 
the isospin indices of the $\theta$ function, become redundant and can be 
omitted, i.e., $\theta^{\sigma;I_{i}I_{j}}_{ij;\mu\nu} \to \theta^{\sigma}_{\mu\nu}$.

The total cross section in the center-of-mass frame is given by
\begin{equation}
\begin{split}
& \sigma = (4\pi)^{3} \int p^{2}dp \int q^{2}dq \int 
k^{2}dk \; \delta(E_{f}-E_{i}) \\
& \hspace{0.3cm} \times \frac{(2\pi)^{4}}{|\vec{v}_{K^{-}}-\vec{v}_{{}^{3}\mathrm{He}}|} 
\, |\mathcal{T}|^{2},
\end{split}
\label{uq12a}
\end{equation}
where $\mathcal{T}$ is the scattering amplitude defined in 
Eq.~(\ref{uq12}). The initial and final energies are given by
\begin{equation}
\begin{split}
E_{i} &= \frac{P_{K^{-}}^{2}}{2m_{K^{-}}} 
+ \frac{P_{K^{-}}^{2}}{2m_{{}^{3}\mathrm{He}}}
+ \Delta m \, c^{2} - B_{{}^{3}\mathrm{He}}, \\
E_{f} &= \frac{k^{2}(m_{\pi}+m_{\Sigma})}{2m_{\pi}m_{\Sigma}} 
+ \frac{q^{2}(m_{n}+m_{p})}{2m_{n} m_{p}} \\
&\quad + \frac{p^{2}(m_{p}+m_{n}+m_{\pi}+m_{\Sigma})}
{2(m_{p}+m_{n})(m_{\pi}+m_{\Sigma})},
\end{split}
\label{uq12b}
\end{equation}
where $\Delta m = m_{K^{-}} + m_{p} - m_{\pi} - m_{\Sigma}$ and 
$P_{K^{-}}$ is the kaon momentum in the center-of-mass frame.
\section{Description of Two-Body Interactions}
\label{put}

A reliable description of the two-body interactions is essential for a 
realistic treatment of the $K^- + {}^{3}\mathrm{He}$ reaction. In the 
present work, all interactions are represented in a separable form, 
which allows for an efficient implementation of the few-body AGS equations 
and provides a consistent framework for the $\bar{K}NNN$ system and its 
subsystems.

The antikaon--nucleon ($\bar{K}N$) interaction is modeled using three 
different potentials in order to assess the model dependence of the 
results: the phenomenological SIDD1 and SIDD2 models, and the chiral 
interaction developed by Ikeda \emph{et al.}~\cite{ch6,ref1}. The SIDD1 
and SIDD2 potentials are energy-independent coupled-channel separable 
interactions constrained by low-energy $\bar{K}N$ scattering data and 
kaonic hydrogen measurements. In contrast, the chiral model is based on 
SU(3) chiral effective field theory and provides an energy-dependent 
description of the coupled-channel $\bar{K}N$--$\pi\Sigma$ dynamics near 
threshold. In the chiral interaction, the $\Lambda(1405)$ resonance 
emerges dynamically through coupled-channel effects without assuming a 
predefined pole structure. This set of interactions enables a systematic 
investigation of the sensitivity of the calculated observables to the 
underlying $\bar{K}N$ dynamics, particularly in the subthreshold region.

For the SIDD1 potential, the form factor is taken in the Yamaguchi form,
\begin{equation}
g_{i}(k) = \frac{1}{k^2 + \beta_i^2}, 
\qquad i \in \{\bar{K}N, \pi\Sigma\},
\label{uq13}
\end{equation}
while for the SIDD2 model it is modified as
\begin{equation}
g_{i}(k) = \frac{1}{k^2 + \beta_i^2} 
+ \frac{s \beta_i^2}{(k^2 + \beta_i^2)^2}, 
\qquad i \in \{\bar{K}N, \pi\Sigma\},
\label{uq14}
\end{equation}
where the parameter $s$ is set to zero in the $\bar{K}N$ channel.

The nucleon--nucleon ($NN$) interaction is described by the separable 
PEST potential, which reproduces low-energy phase shifts and deuteron 
properties with good accuracy~\cite{ref3}.

In the present calculations, both the $\bar{K}N$ and $NN$ interactions 
are restricted to the $s$-wave, which captures the dominant contribution 
while keeping the computational complexity under control.

Within the separable framework, the two-body $t$-matrix can be written 
in factorized form as
\begin{equation}
t_{ij}(k,k';E) = g_i(k)\, \tau_{ij}(E)\, g_j(k'),
\label{uq15}
\end{equation}
where $g_i(k)$ and $g_j(k')$ are the form factors, and $\tau_{ij}(E)$ 
is the reduced propagator encoding the interaction dynamics.

The reduced propagator is obtained from
\begin{equation}
\tau(E) = \left[ 1 - \Lambda G(E) \right]^{-1} \Lambda,
\label{uq16}
\end{equation}
where $\Lambda$ is the matrix of coupling strengths and $G(E)$ denotes 
the two-body Green's function. The resulting $t$-matrices serve as 
essential input for the subsequent treatment of the three-body 
$\bar{K}NN$ system.

In the present work, the four-body AGS equations are formulated within 
the $\bar{K}NNN$ model space. The coupling to the $\pi\Sigma$ channel is 
incorporated through the exact optical $\bar{K}N-\pi\Sigma$ interaction, 
which reproduces the elastic $\bar{K}N$ amplitude of the full coupled-
channel calculation. Consequently, the $\pi\Sigma NN$ channel is not 
included explicitly in the model space. As a result, no explicit $\Sigma N$ 
and $\pi N$ interactions are treated dynamically in the present calculation.
\section{Results and Discussions}
\label{result}
Before presenting the numerical results, it is essential to clarify the strategy 
adopted for treating the singularities that arise in the integral equations and 
transition amplitudes. These singularities originate from the driving term 
$\mathcal{R}$ in Eq.~\ref{uq1}, as well as from the $\tau$ and $\mathcal{M}$ 
operators appearing in Eq.~\ref{uq3}. This issue is particularly important in 
the present reaction due to the presence of coupled-channel dynamics and 
subthreshold $\bar{K}N$ interactions.

The singularities associated with the two-body propagator $\tau$ are treated 
analytically. In contrast, the moving singularities generated by the 
$\mathcal{M}$ and $\mathcal{R}$ terms require a dedicated numerical treatment.

To handle these singular structures in a stable and controlled manner, we employ 
the \emph{point method}~\cite{q1,q2}, which has been widely used in few-body 
calculations based on Faddeev--AGS equations. The key idea of this method is to 
evaluate the amplitudes at complex energies of the form $E + i\epsilon_k$, where 
$\epsilon_k$ are small positive parameters. At these shifted energies, the kernel 
is free of singularities and the integral equations remain well-defined and 
numerically stable.

The physical amplitudes on the real energy axis are then obtained through an 
analytic extrapolation of the results calculated at complex energies, typically 
implemented using a Schlessinger-type interpolation. In this way, the physical 
limit $\epsilon_k \to 0$ is reconstructed without directly encountering the 
singularities.

In practice, the method involves solving the integral equations on a 
discretized momentum grid for several values of $\epsilon_k$. This 
procedure ensures a consistent treatment of threshold behavior, branch 
points, and coupled-channel effects across the entire kinematical region. 
As a result, the extracted invariant-mass spectra are free from spurious 
oscillations and numerical instabilities that would otherwise arise from 
moving singularities. The point method therefore provides a reliable and 
numerically stable framework for few-body calculations involving strongly 
energy-dependent interactions, such as the $\bar{K}N$ system.
\subsection{$\pi\Sigma$ invariant-mass spectra in the $K^- + {}^{3}\mathrm{He}$ reaction}
In this section, we analyze the $\pi\Sigma$ invariant-mass spectra for the 
in-flight reaction $K^- + {}^{3}\mathrm{He}\to \pi^{0}\Sigma^{0}+d$. The 
calculations are performed for incident kaon momenta of $50$, $100$, $200$, 
and $300\,\mathrm{MeV}/c$, covering both near-threshold and higher-energy 
regimes. This allows us to examine the stability of the spectral features 
and their sensitivity to the incident energy.

\begin{figure*}[htb]
\centering
\includegraphics[width=16.cm]{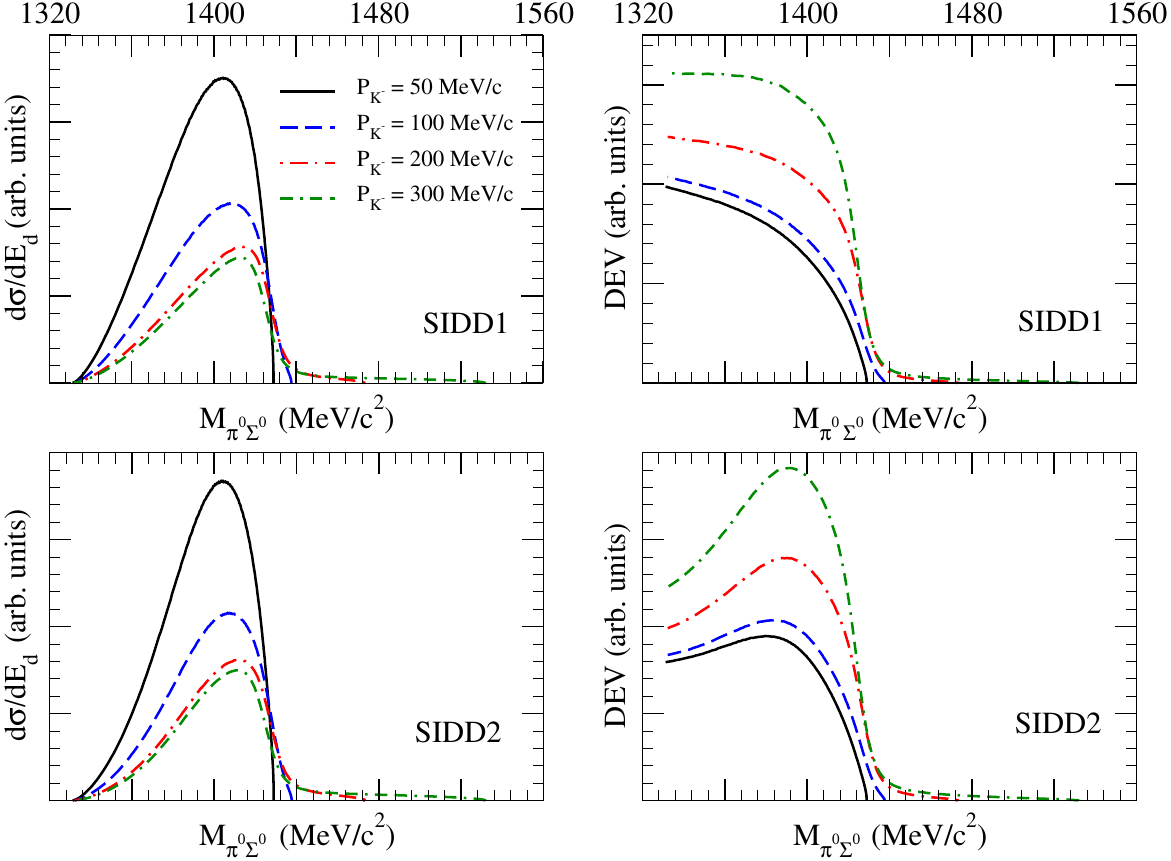} 
\caption{(Color online) 
The invariant mass spectrum of the $(\pi^{0}\Sigma^{0})$ system, 
equivalently expressed as the $d$--particle missing--mass spectrum 
(shown in the left panels), is presented for the transition 
$(K^-{p}) + (pn)_{s=1} \to d + \pi^{0}\Sigma^{0}$. The kaon momentum 
in the center--of--mass frame ranges from $50$ to $300~\mathrm{MeV}/c$. 
To isolate the dynamical effects from kinematical ones, the deviation 
mass spectrum was also calculated (shown in the right panels).}
\label{fig4}
\end{figure*}

As a first step, we consider a simplified three-body approximation, in 
which the kaon interacts with a single nucleon while the remaining two 
nucleons are treated as a spectator deuteron. This approach isolates the 
dominant $\bar{K}N \to \pi\Sigma$ conversion mechanism and provides a 
transparent reference for identifying the main dynamical features of the 
spectrum. The resulting invariant-mass distributions are shown in Fig. 
\ref{fig4}, together with the corresponding deviation spectra obtained by 
normalizing to a non-resonant phase-space baseline. Since the simplified 
treatment employed here does not provide a reliable absolute normalization 
of the reaction amplitude, the spectra shown in Fig.~\ref{fig4} are 
presented in arbitrary units and are intended only for a qualitative 
comparison of the spectral shape.

Within this approximation, the $\pi\Sigma$ spectrum is largely governed by 
the $\bar{K}N(I=0)$ dynamics and exhibits a clear $\Lambda(1405)$-like 
structure. The deviation spectra further enhance this feature by removing 
kinematical distortions, thereby providing a clearer view of the underlying 
dynamical contributions.

The interpretation of the observed enhancement in the $\pi\Sigma$ invariant-mass 
spectrum requires particular care. In the four-body framework, the reaction 
dynamics include not only the $\Lambda(1405)$-dominated $\bar{K}N$ subsystem, 
but also the $(\bar{K}N)+(NN)$ ($H$-type) configuration. Since the $\bar{K}N$ 
interaction is itself governed by the $\Lambda(1405)$ resonance, the energy 
region associated with the $(\bar{K}N)+(NN)$ subsystem strongly overlaps with 
the subthreshold $\bar{K}N$ dynamics. Consequently, the observed peak structure 
cannot be straightforwardly interpreted as an independent quasi-bound 
$(\bar{K}N)+(NN)$ state.

The binding energy and width of the $(\bar{K}N)+(NN)_{I=0}$ subsystem 
are obtained by solving the single-channel Faddeev equations~(\ref{uq10}). 
Using the SIDD1 potential for the antikaon--nucleon interaction, we obtain 
$B = 19.5~\mathrm{MeV}$ and $\Gamma = 88.6~\mathrm{MeV}$. For the SIDD2 
potential, the corresponding values are $B = 25.5~\mathrm{MeV}$ and 
$\Gamma = 69.4~\mathrm{MeV}$. Finally, for the chiral interaction model, 
the binding energy and width are found to be $B = 15.6~\mathrm{MeV}$ 
and $\Gamma = 38.6~\mathrm{MeV}$, respectively. The obtained energies lie 
in the same region where the $\Lambda(1405)$ contribution dominates the 
$\pi\Sigma$ spectrum. This overlap makes it difficult to disentangle 
possible $(\bar{K}N)+(NN)$ quasi-bound effects from the underlying 
$\Lambda(1405)$ dynamics. These results are consistent with those reported 
in Ref.~\cite{ph5} and demonstrate the strong sensitivity of the 
$(\bar{K}N)+(NN)_{I=0}$ quasi-bound state to the underlying $\bar{K}N$ 
interaction model. The corresponding pole positions and widths for the 
$(\bar{K}N)_{I=0}$, $\bar{K}(NN)_{I=1}$, and $(\bar{K}N)+(NN)_{I=0}$ 
systems are summarized in Table~\ref{tab1}.

\begin{figure*}[htb]
\centering
\includegraphics[width=16cm]{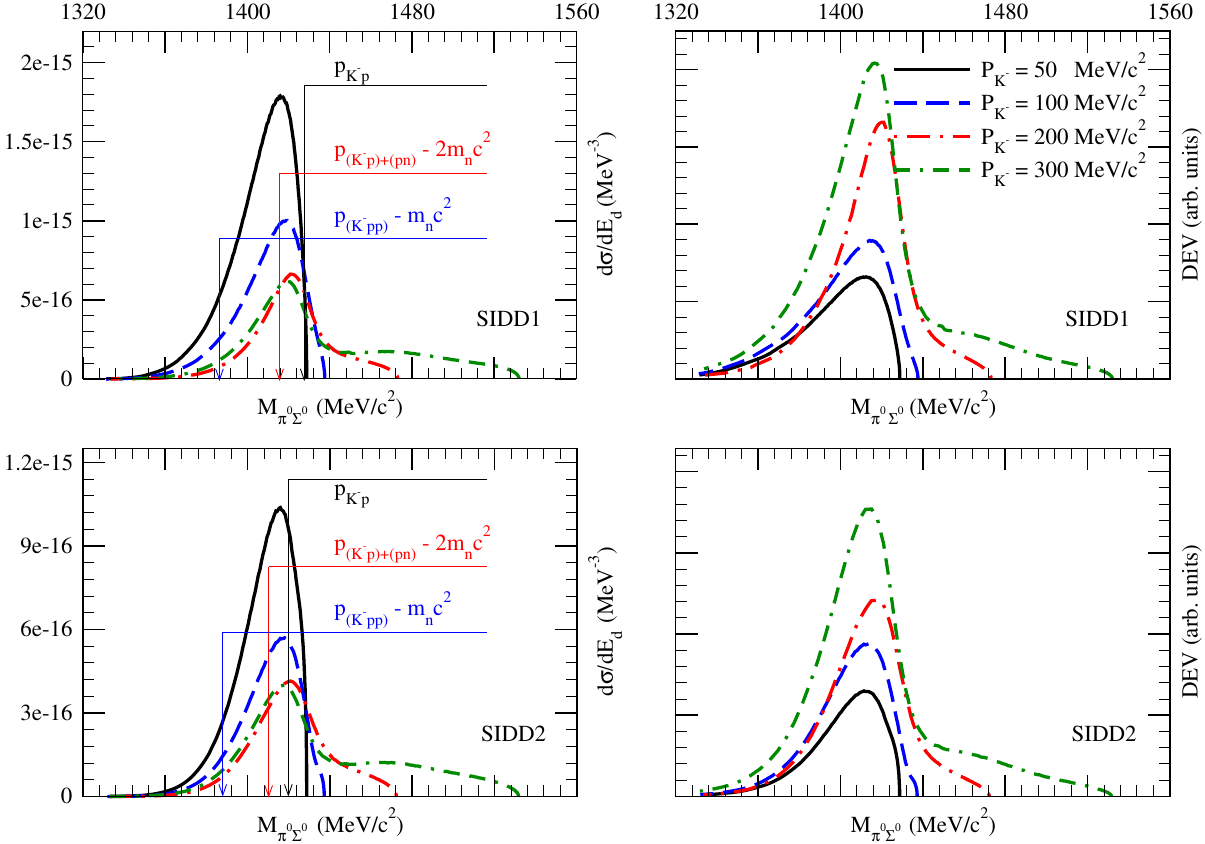}  
\caption{(Color online) 
The interpretation is the same as that for Fig.~\ref{fig4}, but here the 
$(\pi^{0}\Sigma^{0})$ invariant-mass spectrum is obtained using the  
four-body calculation. The pole positions ($p_{X}$) for the $K^{-}p$, 
$K^{-}pp$, and $K^{-}p+pn$ systems are indicated by the black, red, and blue 
lines, respectively.}
\label{fig5}
\end{figure*}

We then proceed to the four-body calculation, in which all partitions 
and multiple-scattering processes are treated consistently within the 
Faddeev--AGS framework. The corresponding results are presented in Fig. 
\ref{fig5}. In contrast to the three-body approximation, the full calculation 
incorporates additional couplings between different configurations, including 
configurations involving the $\bar{K}NN$ subsystem.

A comparison between Figs.~\ref{fig4} and \ref{fig5} reveals that the overall 
$\Lambda(1405)$ structure persists across all considered momenta, indicating 
that its production mechanism is robust against both the incident energy and 
the inclusion of four-body dynamics. At the same time, noticeable modifications 
in the spectral shape are observed, reflecting the influence of multiple scattering 
and coupled-channel effects beyond the simplified picture.

In particular, the detailed shape and peak position of the invariant-mass 
distribution show a clear dependence on the underlying $\bar{K}N$ interaction 
model. This sensitivity highlights the diagnostic power of the $\pi\Sigma$ 
spectrum as a probe of subthreshold $\bar{K}N$ dynamics.

In the present calculations, only $s$-wave two-body interactions are included. 
As a result, the spectra reflect exclusively the $s$-wave dynamics of the 
coupled $\bar{K}N$--$\pi\Sigma$ system, even above the $\bar{K}N$ threshold 
\cite{fe1}. While this restriction captures the dominant contribution associated 
with the $\Lambda(1405)$, the role of higher partial waves is beyond the scope 
of the present study.

Finally, in Fig.~\ref{fig6}, we present the invariant-mass spectra obtained 
using a chiral energy-dependent $\bar{K}N$ interaction. The comparison with 
the phenomenological models further illustrates the model dependence of the 
spectral features and provides additional constraints on the underlying dynamics. 
The smaller magnitude obtained with the chiral interaction originates from its 
weaker subthreshold attraction compared with the phenomenological SIDD1 and 
SIDD2 models, leading to smaller transition amplitudes and, consequently, 
smaller cross sections.
\begin{table*}[t]
\caption{ Pole positions (in MeV) obtained for the \( \bar{K}N \), 
\( \bar{K}(NN)_{s=0} \), and \( (\bar{K}N)+(NN)_{I=0} \) systems 
using different models of the \( \bar{K}N\text{--}\pi\Sigma \) 
interaction. The calculations are performed with the phenomenological 
SIDD1 and SIDD2 potentials together with the chiral energy-dependent 
interaction \cite{ch6,ref1}. While the SIDD1 potential generates a 
single-pole description of the \( \Lambda(1405) \), both the SIDD2 
and chiral models exhibit the characteristic two-pole structure 
associated with this resonance. The results listed in the second and 
third rows are obtained from the single-channel Faddeev equations 
given in Eqs.~(\ref{uq5}) and (\ref{uq10}), respectively.}
\centering
\begin{tabular}{cccc}
\hline\hline\noalign{\smallskip}
&\,  $\mathrm{SIDD1}$ \, & \, $\mathrm{SIDD2}$ \, & \, $\mathrm{Chiral}$  \\
\noalign{\smallskip}\hline
\noalign{\smallskip}
$\bar{K}N$ first pole \, & \, $1428.1-i46.6$~\cite{ref1} \, 
& \, $1418.1-i56.9$~\cite{ref1} \, & \, $1420.6-i20.3$~\cite{ch6} \\
$\bar{K}N$ second pole \, & \, $-$ \, & \, $1382.0-i104.2$~\cite{ref1} \, 
& \, $1343.0-i72.5$~\cite{ch6} \\
\hline\noalign{\smallskip}
$K^{-}pp$ pole position \, & \, $2325-i34$ \, & \, $2325-i24$ \, & \, $2346-i22$ \\
\hline\noalign{\smallskip}
$K^{-}p+pn$ pole position \, & \, $3293-i44$ \, & \, $3287-i34.7$ \, & \, $3297-i19.3$ \\
\noalign{\smallskip}
\hline\hline
\end{tabular}
\label{tab1} 
\end{table*}
\subsection{Deviation $\pi^{0}\Sigma^{0}$ Mass Spectrum}
\begin{figure*}[t]
\centering
\includegraphics[width=16cm]{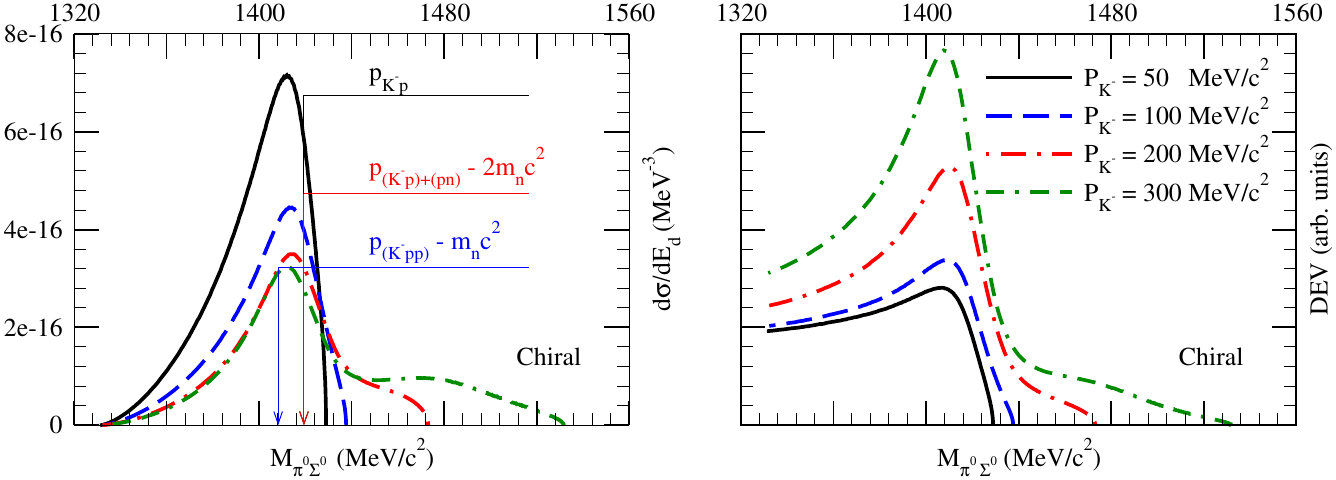}  
\caption{(Color online) 
The explanations are the same as those for Fig.~\ref{fig5}. However, in 
this case, the $(\pi^{0}\Sigma^{0})$ invariant--mass spectrum was extracted 
using a chiral energy--dependent model of the $\bar{K}N$ interaction.
}
\label{fig6}
\end{figure*}

To further elucidate the dynamical origin of structures appearing in the 
$\pi\Sigma$ invariant-mass distributions, it is useful to examine the 
so-called \emph{deviation spectrum}~\cite{dv1,dv2,dv3}. This quantity is 
designed to reduce kinematical distortions that naturally arise in few-body 
reactions, thereby enhancing spectral features associated with the underlying 
$\bar{K}N$ dynamics. The deviation spectrum is defined as
\[
   \mathrm{DEV}(M_{\pi\Sigma}) \;=\; 
   \frac{(d\sigma/dE_{d})_{\mathrm{full}}(M_{\pi\Sigma})}
        {(d\sigma/dE_{d})_{\mathrm{nonres}}(M_{\pi\Sigma})} \, ,
\]
where $(d\sigma/dE_{d})_{\mathrm{full}}$ denotes the calculated or 
experimentally observed spectrum, which includes both dynamical and 
kinematical effects, while $(d\sigma/dE_{d})_{\mathrm{nonres}}$ 
represents a reference spectrum constructed by setting the scattering 
amplitude in Eq.~\ref{uq12} equal to unity while retaining the 
kinematical structure of the reaction. The resulting distribution 
therefore accounts for the phase-space effects without contributions 
from dynamically generated resonant structures. The corresponding 
deviation spectra calculated in this work are shown in the right 
panels of Figs.~\ref{fig4}, \ref{fig5}, and \ref{fig6}.

The motivation for introducing the deviation spectrum arises from the fact 
that multi-body kinematics—such as phase-space enhancements near thresholds, 
momentum sharing among final-state particles, and Jacobian factors—can 
significantly distort the raw invariant-mass distributions. By dividing out 
these predominantly kinematical effects, the deviation spectrum enhances the 
visibility of genuine dynamical contributions. As a result, resonant structures 
such as the $\Lambda(1405)$ tend to appear with improved contrast and with 
spectral features more directly connected to the underlying dynamical amplitudes, 
although residual distortions and coupled-channel effects may still remain.

In this sense, the deviation spectrum provides a sensitive diagnostic tool 
for probing the subthreshold behavior of the $\bar{K}N$ interaction. Since 
different interaction models imprint distinct dynamical modifications on the 
full spectrum relative to the kinematical baseline, the ratio 
$\mathrm{DEV}(M_{\pi\Sigma})$ offers enhanced discriminatory power compared 
to the raw invariant-mass distribution. This makes it particularly useful 
for constraining theoretical models and for clarifying the dynamical origin 
of structures appearing in few-body kaonic reactions.

\subsection{Possible Effects of the \texorpdfstring{$K^{-}pp$}{K-pp} Configuration 
on the \texorpdfstring{$\pi\Sigma$}{pi-Sigma} Spectrum}

In the three-body treatment of the $K^- + {}^3\mathrm{He}$ interaction, 
only the $(\bar{K}N)+(NN)_{s=1}$ configuration is included in the model 
space, and other possible interaction channels in Eq.~\ref{uq2} are not 
included. As a result, the $n + K^-pp$ channel does not emerge as a 
separate identifiable structure in the $\pi\Sigma$ invariant-mass spectrum. 
The observed peak structure may instead be associated with a $\Lambda(1405)$-like 
resonance or a quasi-bound state in $(\bar{K}N)+(NN)_{s=1}$ configuration.

In contrast, a four-body calculation couples all relevant configurations,
\begin{equation}
(\bar{K}NN)_{s=0,1}+N \;\leftrightarrow\; \bar{K}+(NNN) \;\leftrightarrow\; 
(\bar{K}N)+(NN)_{s=0,1},
\label{uq17}
\end{equation}
such that the $\Lambda(1405)$ subsystem becomes coupled to the attractive 
$\bar{K}NN_{I=0}$ configuration. This coupling leads to modifications in 
the $\pi\Sigma$ invariant-mass spectrum.

First, the strength distribution in the low-energy region is modified, leading 
to changes in the shape of the $\Lambda(1405)$-dominated spectrum that may be 
associated with the coupling to $\bar{K}NN$ dynamics. Second, the spectrum may 
exhibit a suppression in the low-mass region, which reflects the effect of 
coupled-channel dynamics involving different $\bar{K}NN$ configurations.

These effects are absent in the three-body approximation, indicating that they 
originate from the underlying four-body dynamics rather than from the elementary 
$\bar{K}N$ interaction alone. Although no distinct $K^-pp$ peak appears in the 
$\pi\Sigma$ invariant-mass spectrum, the four-body dynamics modify the spectral 
shape through the interplay between the $\bar{K}NN$ system and the effective 
$\bar{K}N-\pi\Sigma$ coupling. The observed modification of the $\pi\Sigma$ strength 
may therefore be interpreted as an indirect manifestation of the $\bar{K}NN$ 
dynamics within the four-body system.

The absence of a distinct $K^-pp$ peak in the present $\pi\Sigma$ spectrum should 
not be interpreted as the absence of $\bar{K}NN$ dynamics. Rather, the manifestation 
of the quasi-bound state is strongly channel dependent and may appear through 
distortions of the $\Lambda(1405)$-dominated line shape rather than as a separate 
resonance peak.
\subsection{The coupled-channel AGS calculation of the three-body subsystems}
\label{cou}
In the preceding subsections, we solved the single-channel AGS equations for 
the \(\bar{K}NNN\) system and its relevant subsystems. The effects of transitions 
to the lower-lying meson--baryon channels were incorporated through the exact 
optical potential for the \(\bar{K}N\) interaction. However, in this single-channel 
treatment, the explicit contribution of the \(\pi\Sigma\to\pi\Sigma\) amplitude, 
\(\tau_{\pi\Sigma\to\pi\Sigma}\), to the coupled-channel few-body dynamics is 
not included.

Therefore, the single-channel treatment employed in the preceding subsections 
does not fully account for the channel-dependent dynamics that shape the \(\pi\Sigma\) 
invariant-mass distribution. To investigate the effect of explicitly including the 
\(\pi\Sigma\) channel and to assess the reliability of the single-channel results, 
we extend the present analysis by solving the coupled-channel Faddeev equations for 
the \(\bar{K}NN\)--\(\pi\Sigma N\) system and the corresponding transition problem 
involving the \(\bar{K}N+NN\) and \(\pi\Sigma+NN\) configurations. This extension 
allows us to examine how the explicit coupled-channel dynamics modifies the calculated 
\(\pi\Sigma\) invariant-mass spectrum for the reaction \(K^-+{}^3\mathrm{He}\to d+\pi\Sigma\).

In addition to the meson--baryon interactions, this calculation requires 
interactions in the \(\pi N\) and \(\Sigma N\) subsystems. In the present 
study, the \(\pi N\) interaction is neglected, whereas the \(\Sigma N\) 
interaction is described using the potential models of Ref.~\cite{t12}. The 
resulting spectra are then compared with those obtained using the single-channel 
optical-potential approach, allowing us to assess the influence of the explicit 
\(\pi\Sigma\) channel and the adopted \(\Sigma N\) interaction on the predicted 
invariant-mass distribution.

To explicitly include the \(\pi\Sigma+NN\) channel, the single-channel Faddeev 
equations in Eq.~\(\ref{uq10}\) must be generalized to a coupled-channel form. 
This requires extending the channel indices to account for the \(\bar{K}N\) 
and \(\pi\Sigma\) components. With the coupled-channel Faddeev amplitudes, the 
transition amplitude for \(K^-+{}^3\mathrm{He}\to d+(\pi\Sigma)\) is modified to 
include both the transition from the initial \(\bar{K}N\) channel to the final 
\(\pi\Sigma\) channel and the contribution associated with elastic scattering in 
the \(\pi\Sigma\) channel. The resulting amplitude takes the form
\begin{equation}
\begin{split}
& \mathcal{T} = 
 \sum_{I=0,1} \sum_{\mu\lambda\nu} \mathcal{A}^{I0,\mu\lambda}_{1(1)3(2)} 
 (P_{K^{-}},p;E) \\ 
&\hspace{0.3cm} \times ~\theta^{\sigma=3}_{\lambda\nu} (p,E) 
[~u^{3;\bar{K}N}_{\nu,2I=0}(q,E)~\tau_{\pi\Sigma-\bar{K}N}^{(I=0)}(p,q;E) \\
& \hspace{0.3cm} +u^{3;\pi\Sigma}_{\nu,2I=0}(q,E)~\tau_{\pi\Sigma-\pi\Sigma}^{(I=0)}(p,q;E)]
~g_{\pi\Sigma}^{(I=0)}(k). 
\end{split}
\label{uq12c}
\end{equation}

\begin{figure}[h]
\centering
\includegraphics[width=8.5cm]{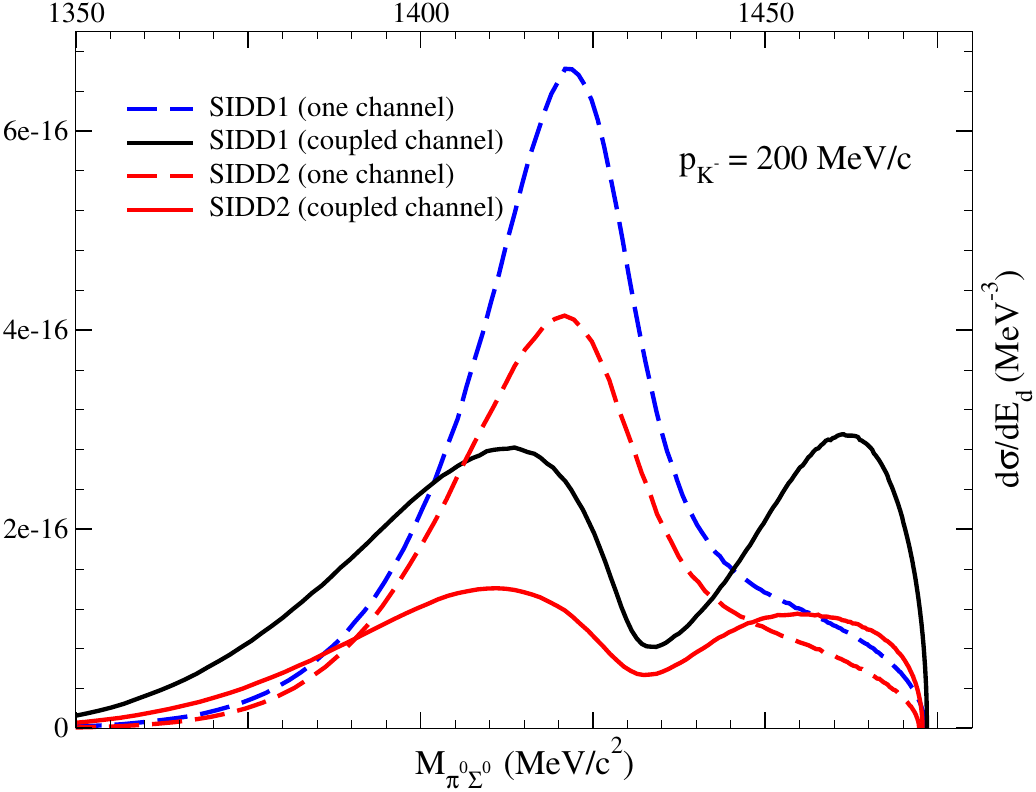} 
\caption{
(Color online) Comparison of the \(\pi^0\Sigma^0\) invariant-mass spectra calculated 
using the single-channel optical-potential (dashed curves) and explicit coupled-channel 
(solid curves) approaches for the SIDD1 and SIDD2 \(\bar{K}N\) interactions at an 
incident kaon momentum of \(p_{K^-}=200\) MeV/c. Unlike the predominantly single-peak 
structures obtained in the single-channel calculations, the coupled-channel spectra 
exhibit two maxima for both interaction models. The comparison demonstrates the 
significant influence of the explicit \(\bar{K}N-\pi\Sigma\) coupling on the detailed 
shape and magnitude of the invariant-mass distribution. }
\label{fig7}
\end{figure}

To examine the effect of explicitly including the \(\pi\Sigma\) channel, we 
compare the coupled-channel results with those obtained using the single-channel 
optical-potential approach at an incident kaon momentum of \(p_{K^-}=200\) MeV/\(c\). 
Figure~\ref{fig7} presents this comparison for the SIDD1 and SIDD2 interaction 
models. In the coupled-channel calculation, both the Faddeev amplitudes and the 
scattering amplitudes are modified by the explicit coupling between the \(\bar{K}N\) 
and \(\pi\Sigma\) channels. The comparison therefore provides a direct assessment 
of the impact of this coupling on the calculated \(\pi^0\Sigma^0\) invariant-mass 
spectrum.

Figure~\ref{fig7} provides a more detailed comparison between the single-channel 
optical-potential and coupled-channel results for the SIDD1 and SIDD2 interactions 
at an incident kaon momentum of $p_{K^-}=200$ MeV/c. A notable feature of the 
coupled-channel spectra is the appearance of two distinct maxima for both interaction 
models, whereas the corresponding single-channel calculations exhibit essentially 
a single dominant peak. This observation is particularly interesting for the SIDD1 
interaction, which generates a single-pole description of the $\Lambda(1405)$, in 
contrast to the two-pole structure obtained with SIDD2. It is therefore important 
to emphasize that the two maxima in the coupled-channel reaction spectrum should 
not be interpreted as a direct manifestation of two $\Lambda(1405)$ poles. The 
invariant-mass distribution is an observable of the complete reaction process and 
is influenced not only by the two-body $\bar{K}N$ amplitude but also by the four
-body dynamics and the coupling between the $\bar{K}N$ and $\pi\Sigma$ channels. 
In particular, as indicated by Eq.~\ref{uq12c}, the production amplitude contains 
contributions associated with both the $\bar{K}N\to\pi\Sigma$ transition and the 
$\pi\Sigma\to\pi\Sigma$ scattering processes. Their combined energy dependence can 
modify the shape of the resulting spectrum and may contribute to the emergence of 
additional structures. Furthermore, the coupled-channel treatment changes the position 
and strength of the $\Lambda(1405)$-related spectral enhancement, with the principal 
peak shifted toward lower invariant masses by approximately $8$ MeV and its magnitude 
reduced compared with the single-channel result. These differences highlight the 
importance of an explicit treatment of the coupled $\bar{K}N$--$\pi\Sigma$ dynamics 
for a reliable description of the $\pi^0\Sigma^0$ invariant-mass spectrum.
\section{Conclusions}
\label{conc}
We have investigated the low-energy interaction between an antikaon and the 
\(^{3}\mathrm{He}\) nucleus by analyzing the \(\pi\Sigma\) invariant-mass 
distribution, equivalently expressed as the deuteron missing-mass spectrum, 
for the reaction \(K^- + {}^{3}\mathrm{He}\to \pi^{0}\Sigma^{0} + d\). The 
calculations were performed within a four-body Faddeev--AGS framework, which 
consistently incorporates multiple scattering and coupled-channel dynamics 
in the \(\bar{K}NNN\) system.

The underlying two-body interactions were modeled using the phenomenological 
SIDD1 and SIDD2 \(\bar{K}N\) potentials together with a chiral interaction, 
combined with the PEST \(NN\) force. All two-body subsystems were restricted 
to the \(s\)-wave channel in order to focus on the dominant low-energy dynamics 
associated with the \(\Lambda(1405)\) resonance. The calculations were carried 
out for incident kaon momenta in the range \(50\)--\(300~\mathrm{MeV}/c\).

For all considered interaction models, the calculated spectra exhibit a 
pronounced enhancement in the subthreshold region of the \(\bar{K}N\) system. 
The resulting spectral structure is largely governed by the \(\bar{K}N(I=0)\) 
dynamics associated with the \(\Lambda(1405)\) resonance, while the detailed 
shape and position of the enhancement depend sensitively on the underlying 
\(\bar{K}N\) interaction model. The persistence of this structure across 
different incident kaon momenta indicates that the 
\(K^- + {}^{3}\mathrm{He}\to \pi^{0}\Sigma^{0} + d\) reaction provides a useful 
probe of subthreshold \(\bar{K}N\) dynamics.

The deviation spectrum introduced in the present work suppresses kinematical 
phase-space effects and enhances the visibility of the underlying dynamical 
structures. This observable therefore provides additional sensitivity to 
differences between various \(\bar{K}N\) interaction models compared with the 
raw invariant-mass spectrum alone.

The present four-body calculations further indicate that possible \(\bar{K}NN\)
-related effects do not appear as a distinct, isolated narrow peak in the 
\(\pi\Sigma\) spectrum. Instead, the coupling to \(\bar{K}NN\) configurations 
modifies the low-energy spectral shape through the four-body dynamics. The 
resulting structures should therefore be interpreted primarily in terms of the 
interplay between the \(\Lambda(1405)\) resonance and the surrounding few-body 
dynamics, rather than as a direct manifestation of a separate deeply bound state.

An additional comparison between the single-channel optical-potential and 
explicit coupled-channel calculations has revealed a significant sensitivity 
of the \(\pi^0\Sigma^0\) invariant-mass spectrum to the treatment of the 
\(\bar{K}N-\pi\Sigma\) coupling. In particular, the coupled-channel calculations 
with both the SIDD1 and SIDD2 interactions exhibit a two-maximum structure, in 
contrast to the predominantly single-peak distributions obtained in the single
-channel approach. This finding demonstrates that the detailed structure of the 
reaction spectrum is governed not only by the pole structure of the \(\Lambda(1405)\), 
but also by the coupled-channel transition amplitudes and their interplay with 
the few-body dynamics. Notably, the appearance of two maxima in the spectrum 
obtained with the one-pole SIDD1 interaction demonstrates that multiple maxima 
in a reaction invariant-mass distribution cannot be interpreted directly as 
evidence for multiple resonance poles. Furthermore, the explicit inclusion of 
the \(\pi\Sigma\) channel shifts the main spectral enhancement toward lower 
invariant masses and reduces its magnitude compared with the single-channel 
results. These findings highlight the importance of an explicit coupled-channel 
treatment for a reliable interpretation of antikaon-induced reactions on light 
nuclei.

The present study represents a step toward a more complete description of antikaon
-induced reactions on light nuclei within a dynamical four-body framework. For a 
quantitatively more accurate comparison with future experimental data, several 
extensions remain necessary, including the incorporation of higher partial waves, 
explicit treatment of the \(\pi\Sigma+d\) channel in the four-body dynamics, and 
a more comprehensive treatment of the coupled-channel few-body dynamics.

\section{Data Availability Statement}
The data supporting the findings of this study are available from the corresponding 
author upon reasonable request. All relevant data generated and analyzed during this 
study are presented in the article.

\end{document}